%% file: iclr2027_conference.tex
\documentclass{article} 
\usepackage{iclr2027_conference,times}

\input{math_commands.tex}

\usepackage{multirow}
\usepackage{algorithm}
\usepackage{algorithmic}
\usepackage{tabularx}
\usepackage{amsmath}
\usepackage{mathtools}
\usepackage{amsthm}
\usepackage[table]{xcolor}
\definecolor{lightblue}{rgb}{0.85,0.93,1.0}
\definecolor{lightpurple}{rgb}{0.93,0.85,1.0}
\usepackage{wrapfig}
\usepackage{microtype}
\usepackage{graphicx}
\usepackage{subcaption}
\usepackage{float}
\usepackage{booktabs}
\usepackage{hyperref}

\title{From Static Compression to Query-Adaptive Representation for Efficient Visual Document Retrieval}

\author{
Ao Zhou$^{1}$, Zechen Sun$^{2}$\thanks{Equal contribution.} , Zhiwei Jiang$^{1}$\thanks{Corresponding author: \texttt{jzw@nju.edu.cn}.} ,
 Zifeng Cheng$^{1}$, Haoru Chen$^{3}$, Qing Gu$^{1}$ \\
$^{1}$Nanjing University \\
$^{2}$Soochow University \\
$^{3}$Independent Researcher.
}

\iclrfinalcopy

\begin{document}

\maketitle

\begin{abstract}
Visual document retrieval aims to efficiently identify fine-grained query-relevant evidence from long and visually rich documents.
Multi-vector retrieval models are effective at localizing such evidence through fine-grained late interaction, but storing and matching hundreds of vectors per page incurs substantial memory and computation costs. Existing compression methods reduce this overhead through pruning or merging, yet the resulting page representations are typically fixed during offline indexing and reused for all future queries. This creates a fundamental mismatch between query-agnostic compression and query-dependent retrieval, since different queries may rely on different semantic aspects of the same page. We propose \textbf{Query-Conditioned Reconstruction (QCR)}, a training-free framework that preserves compact reconstructable variation during indexing and instantiates query-specific page representations at retrieval time. QCR augments static compressed representatives with low-rank residual memory, selectively activates groups with high query-relevant reconstruction potential, and reconstructs query-conditioned vectors without accessing the original full multi-vector representation. A budgeted MaxSim-coverage objective further selects a compact set of complementary vectors for late interaction. Experiments across multiple retrieval encoders and benchmarks show that QCR better preserves Full-Index retrieval quality under aggressive compression, while improving evidence retrieval and downstream long-document question answering. Our code can be obtained from \url{https://github.com/CquptZA/QCR}.
\end{abstract}

\section{Introduction}

Visual document retrieval aims to identify query-relevant pages from visually rich document collections, such as scientific articles, financial reports, presentation slides, and enterprise records \citep{survey,survey2}. Relevant evidence may appear in text, tables, figures, charts, or spatial layouts, and often occupies only a small portion of a page or document \citep{hybrid}. Effective retrieval therefore requires preserving fine-grained visual and semantic cues while efficiently searching over large collections of document pages.
Recent vision-language retrieval systems increasingly rely on fine-grained multi-vector representations for visual document retrieval. ColPali \citep{Colpali} establishes a late-interaction framework that represents each page with multiple localized visual embeddings and matches them against query tokens, while recent multimodal retrieval models such as Jina Embeddings and Nemotron ColEmbed \citep{jina-embeddings,NemotronColEmbedV2} further demonstrate the effectiveness of multi-vector representations for fine-grained document retrieval.
While this design provides strong fine-grained matching, it incurs substantial storage and computation costs because each page may contain hundreds or even thousands of vectors. As document collections \citep{Vidorev2} and document lengths grow \citep{Doclens}, this overhead becomes a major scalability bottleneck, motivating recent work on multi-vector compression through pruning \citep{SAP,visual_cues}, merging \citep{Light-ColPali}, learned latent representations \citep{layout,CDPruner,Chunking}, and structure-aware aggregation \citep{AnchorFold,Sculpting}.

Despite their different designs, most existing compression methods share a fundamental limitation: the compact page representation is determined during offline indexing, before future queries are observed, and is then reused for all subsequent query interactions.
This creates an inherent mismatch between query-agnostic compression and query-dependent retrieval, since different queries may rely on different fine-grained regions or semantic aspects of the same page. Pruning may remove query-specific evidence, while merging can collapse multiple semantic directions into a small set of fixed representatives. Although late interaction is query-aware at the \emph{MaxSim scoring} stage, it can only operate on the information retained in the compressed representation. As compression becomes more aggressive, this mismatch can reduce the score margin between relevant and near-miss pages, making fine-grained ranking around the Top-$K$ cutoff increasingly difficult. This motivates us to preserve compact reconstructable variation during indexing and defer the final instantiation of the page representation until the query is observed.
\begin{wrapfigure}{r}{0.6\columnwidth}
    \centering
    \includegraphics[width=\linewidth]{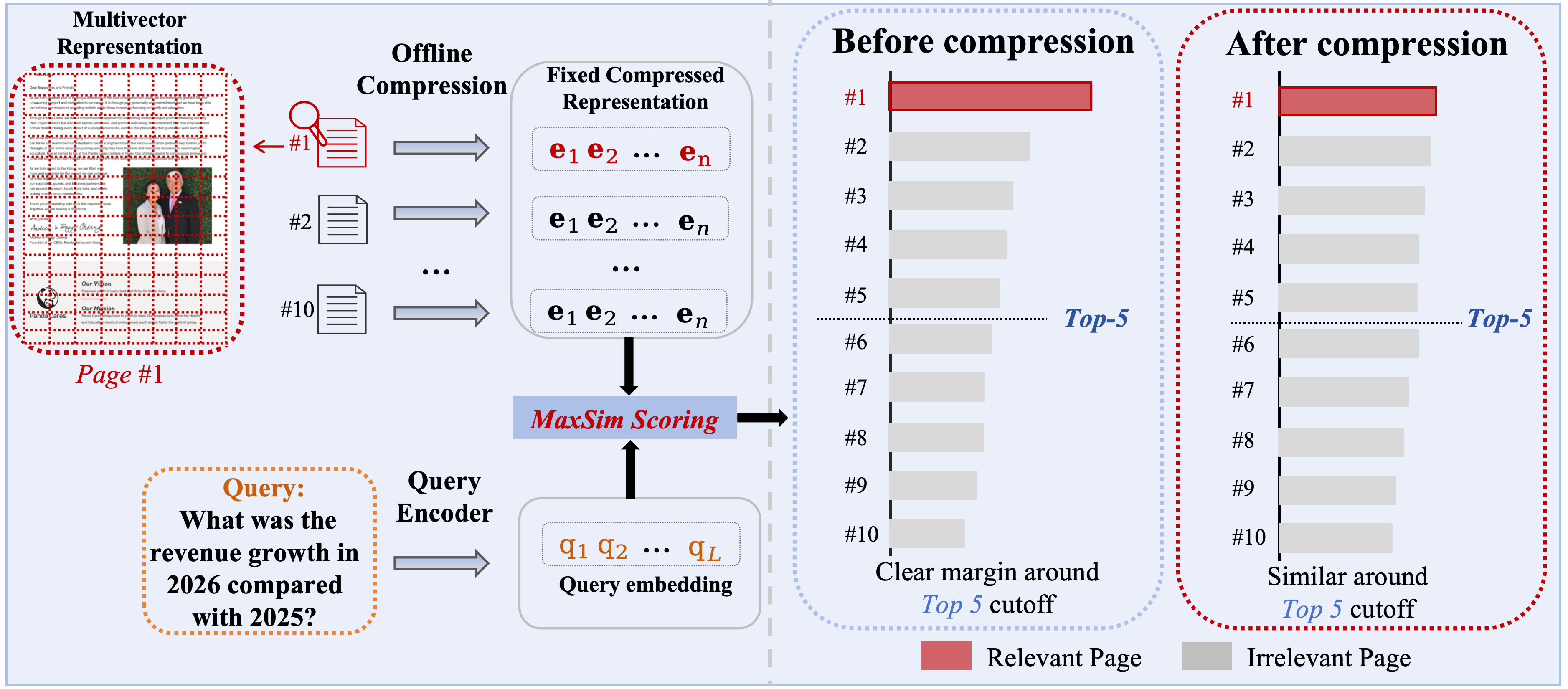}
    \caption{Static compression weakens query-dependent discriminability under aggressive compression.}
    \label{fig:intro}
\end{wrapfigure}

We address this limitation with \textbf{Query-Conditioned Reconstruction (QCR)}, a training-free framework that separates the representation stored at indexing time from the representation used for retrieval. Rather than treating offline compression as the final representation step, QCR augments each compressed page with a lightweight low-rank residual memory that summarizes within-group variation suppressed by static compression. When a query arrives, QCR selectively activates query-relevant residual directions and reconstructs query-specific page vectors without accessing the original full multi-vector representation. The reconstruction is constrained by page-derived residual statistics, so adaptation is restricted to directions supported by the indexed page. In this way, QCR turns a fixed compressed index into a query-adaptive representation while keeping the stored memory compact.
To control query-time cost, QCR reconstructs only a small number of relevant groups for each query token. A residual-aware activation score identifies groups whose static centers or preserved residual variation are likely to support the query, after which closed-form reconstruction generates query-conditioned vectors from the selected groups. Because independently retaining the strongest candidates may produce redundant matches to the same query semantics, we further introduce a budgeted MaxSim-coverage objective that selects at most $B$ complementary vectors to form the final page representation. QCR is applied independently to the compact memory of every page, and the resulting query-specific representations are ranked directly using standard \emph{MaxSim scoring}. The framework introduces no learnable parameters and can be applied on top of different grouping-based compression strategies.
Experiments across multiple retrieval encoders and visual document benchmarks show that QCR better preserves Full-Index retrieval quality under aggressive compression while maintaining a compact index. Our contributions are summarized as follows:
\begin{itemize}
    \item We propose \textbf{Query-Conditioned Reconstruction (QCR)}, a training-free framework that preserves compact residual variation during indexing and reconstructs query-specific representations at retrieval time.

    \item We develop residual-aware group activation and budgeted MaxSim-coverage to selectively reconstruct relevant groups and retain complementary query-specific vectors under a compact representation budget.

    \item We evaluate QCR across multiple retrieval encoders and benchmarks, showing consistent gains in compressed page retrieval and evidence recovery, which further translate to improved downstream long-document QA.
\end{itemize}

\section{Query-Conditioned Reconstruction for Adaptive Compressed Page Retrieval}
\label{sec:method}

Given a query and a document corpus, our goal is to identify query-relevant pages using compact multi-vector representations. QCR separates indexing-time storage from retrieval-time representation construction. During offline indexing, each page is compressed into a compact residual memory that stores static representatives together with a low-rank summary of within-group variation. At retrieval time, the query selectively activates this memory to instantiate a query-specific page representation for scoring.

\begin{figure}[!h]
    \centering
    \includegraphics[width=0.99\linewidth]{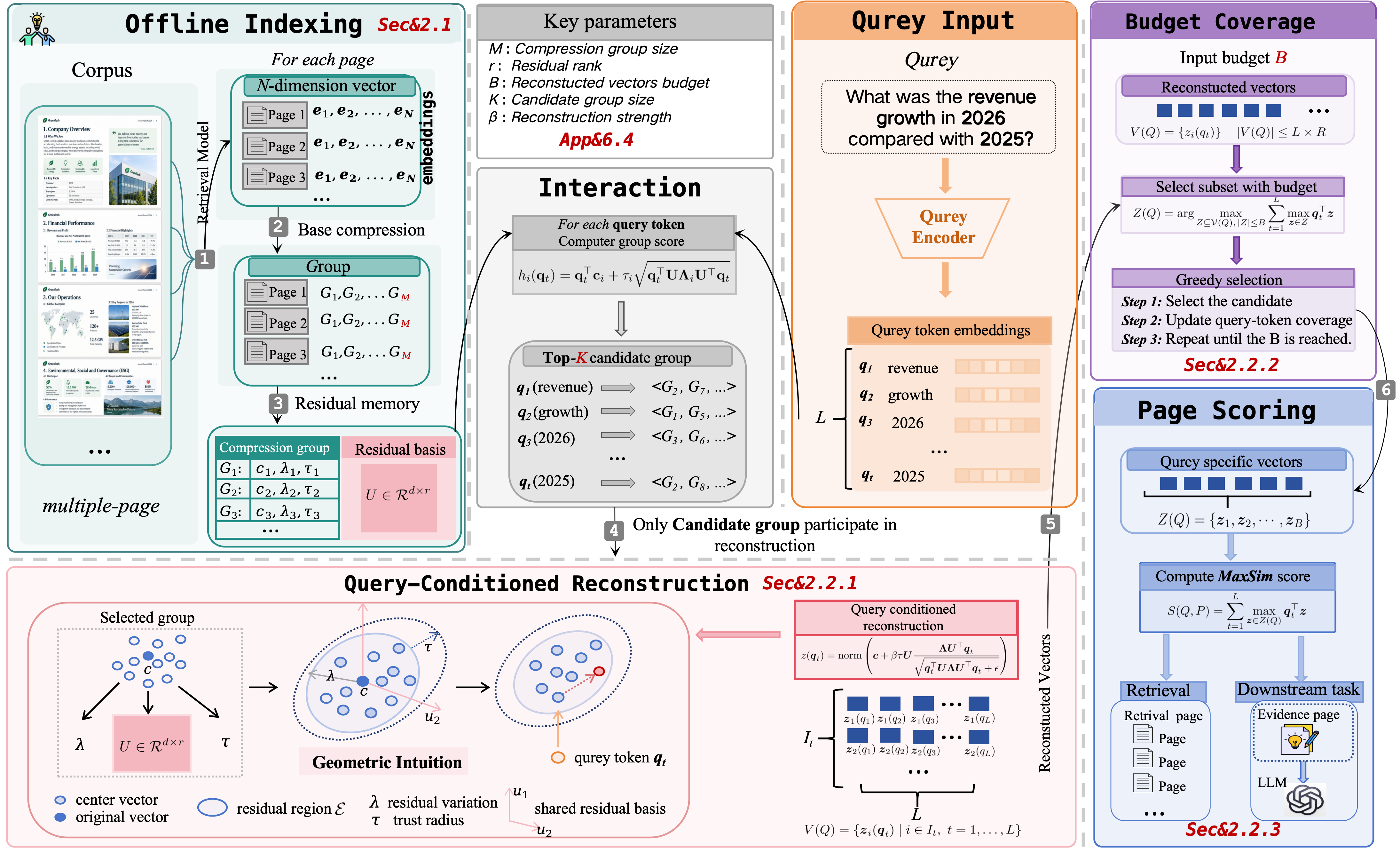}
    \caption{Overview of Query-Conditioned Reconstruction (QCR). Each page is first encoded into a compact residual memory during offline indexing. At retrieval time, query-relevant groups are selectively activated and reconstructed, followed by budgeted MaxSim coverage to obtain the final query-specific representation for page scoring.}
    \label{fig:framework}
\end{figure}
As illustrated in Fig.~\ref{fig:framework}, QCR contains three main components. First, \emph{Compact Residual Memory} augments static compressed representatives with a low-rank summary of within-group variation that would otherwise be suppressed by static compression. Second, \emph{Query-Conditioned Reconstruction} identifies groups with high query-relevant reconstruction potential and selectively reconstructs query-specific vectors from the stored residual memory. Finally, \emph{Budgeted MaxSim Coverage} selects a compact set of complementary vectors that jointly cover different query-token semantics. Reconstruction is restricted to the Top-$K$ groups for each query token, while the final representation is limited to $B=M$ vectors, matching the interaction budget of the corresponding static representation. 

\subsection{Compact Residual Memory}
\label{sec:compact_memory}

Consider a document corpus $\mathcal{D}=\{P_1,\ldots,P_J\}$, where each page $P_j$ is represented by a set of visual embeddings $E_j=\{\bm{e}_{j,n}\}_{n=1}^{N_j}$ with $\bm{e}_{j,n}\in\mathbb{R}^{d}$. Each page is compressed independently. For clarity, we omit the page index and consider a single page $E=\{\bm{e}_n\}_{n=1}^{N}$. A grouping-based base compressor partitions the page embeddings into $M\ll N$ groups $\{G_i\}_{i=1}^{M}$, while QCR is agnostic to the specific grouping strategy.
For each group, we compute its mean center and normalized representative:
\begin{equation}
\bm{c}_i=\frac{1}{|G_i|}\sum_{n\in G_i}\bm{e}_n,
\qquad
\bm{\mu}_i=\frac{\bm{c}_i}{\|\bm{c}_i\|_2}.
\label{eq:group_center}
\end{equation}
Rather than retaining only the fixed representative, QCR additionally preserves a compact summary of the within-group variation that would otherwise be suppressed by static compression. For each $\bm{e}_n\in G_i$, we define the residual $\bm{r}_n=\bm{e}_n-\bm{c}_i$. Collecting all page residuals into $\bm{R}=[\bm{r}_1,\ldots,\bm{r}_N]$, we retain the leading $r$ left singular vectors as a shared low-rank basis $\bm{U}\in\mathbb{R}^{d\times r}$, and project each residual into this subspace as $\bm{a}_n=\bm{U}^{\top}\bm{r}_n$.
For each group, the residual variation is summarized by diagonal second-order statistics:
\begin{equation}
\bm{\lambda}_i
=
\frac{1}{|G_i|}
\sum_{n\in G_i}
(\bm{a}_n\odot\bm{a}_n),
\qquad
\bm{\Lambda}_i
=
\operatorname{diag}(\bm{\lambda}_i).
\label{eq:residual_variation}
\end{equation}
Together with a group-specific trust radius $\tau_i$, these statistics define a local feasible region
\begin{equation}
\mathcal{E}_i
=
\left\{
\bm{c}_i+
\bm{U}\bm{\Lambda}_i^{1/2}\bm{a}
:
\|\bm{a}\|_2\leq\tau_i
\right\}.
\label{eq:ellipsoid}
\end{equation}
The trust radius $\tau$ is determined from a fixed quantile of the empirical whitened residual norms within each group; the detailed estimation procedure is provided in Appendix~\ref{app:trust_radius}. The resulting compact memory is $\mathcal{M}=(\bm{U},\{\bm{c}_i,\bm{\lambda}_i,\tau_i\}_{i=1}^{M})$, which stores each group center together with a compact summary of its within-group variation. The feasible region $\mathcal{E}$ is defined before normalization, and reconstructed vectors are normalized for late-interaction scoring, allowing each group to be selectively adapted to the query.

\subsection{Query-Conditioned Reconstruction with Budgeted Coverage}
\label{sec:qcr}
\subsubsection{Query-Conditioned Reconstruction}

Let $Q=\{\bm{q}_t\}_{t=1}^{L}$ denote the normalized query-token embeddings. Reconstructing every compressed group for every query token would introduce unnecessary computation. We therefore first estimate which groups have high query-relevant reconstruction potential and restrict explicit reconstruction to only a small subset.
Because the final retrieval score is computed using normalized vectors, we adopt a cosine-aware activation criterion. Let
$\bm{P}_i=\bm{I}-\bm{\mu}_i\bm{\mu}_i^\top$
denote the projection onto the tangent space orthogonal to the normalized group center $\bm{\mu}_i$. For query token $\bm{q}_t$, we define the activation score
\begin{equation}
\bar h_i(\bm{q}_t)
=
\bm{q}_t^\top\bm{\mu}_i
+
\frac{\tau_i}{\|\bm{c}_i\|_2}
\sqrt{
\bm{q}_t^\top
\bm{P}_i
\bm{U}\bm{\Lambda}_i\bm{U}^\top
\bm{P}_i
\bm{q}_t
}.
\label{eq:support_score}
\end{equation}
The first term measures the similarity between the query token and the static group representative, while the second estimates the additional query alignment supported by the preserved residual variation around that center. For each query token, we retain only the Top-$K$ groups according to $\bar h_i(\bm{q}_t)$. Unlike selection based solely on static similarity, this criterion can activate a group whose center is not among the closest matches but whose residual memory contains query-relevant variation. We emphasize that $\bar h_i$ is an efficient first-order cosine-aware surrogate rather than the exact maximum cosine similarity attainable within the normalized feasible region.
For each activated group, we next construct a feasible reconstruction direction aligned with the query. Specifically, we define
\begin{equation}
\bm{v}_i(\bm{q}_t)
=
\tau_i\bm{U}
\frac{
\bm{\Lambda}_i\bm{U}^{\top}\bm{P}_i\bm{q}_t
}{
\sqrt{
\bm{q}_t^{\top}\bm{P}_i
\bm{U}\bm{\Lambda}_i\bm{U}^{\top}
\bm{P}_i\bm{q}_t+\epsilon
}
},
\qquad
\bm{z}_i(\beta,\bm{q}_t)
=
\operatorname{norm}
\left(
\bm{c}_i+\beta\bm{v}_i(\bm{q}_t)
\right),
\label{eq:qcr_reconstruction}
\end{equation}
where $\beta\in[0,1]$ controls how far the reconstruction moves along the feasible residual direction. Rather than treating $\beta$ as a global hyperparameter, we select it analytically for each query--group pair by maximizing the cosine alignment
$\bm{q}_t^\top\bm{z}_i(\beta,\bm{q}_t)$
over $\beta\in[0,1]$. This one-dimensional objective admits a closed-form stationary point, and we choose the best feasible value among the stationary point and the two interval boundaries. The detailed solution is provided in Appendix~\ref{app:cosine_oracle}. QCR does not recover specific original vectors; instead, it instantiates query-specific vectors from the residual variation preserved around each group center. The query selects useful directions, while page-derived residual statistics constrain the feasible adaptation, without accessing the original full multi-vector representation.

\subsubsection{Budgeted MaxSim Coverage}
Applying reconstruction to the activated groups produces a set of query-conditioned candidates for each page. Let $\mathcal{I}_t$ denote the Top-$K$ groups activated for query token $\bm{q}_t$. Together with the static representatives, the within-page candidate pool is:
\begin{equation}
\mathcal{V}(Q)
=
\{\bm{\mu}_i\}_{i=1}^{M}
\cup
\{\bm{z}_i(\bm{q}_t)
\mid
i\in\mathcal{I}_t,\,
t=1,\ldots,L\}.
\label{eq:candidate_pool}
\end{equation}
The candidate pool contains at most $M+LK$ vectors. Retaining all reconstructed candidates would increase the subsequent late-interaction cost, while independently selecting the highest-scoring candidates may allocate multiple representation slots to the same query semantics and leave other query tokens insufficiently covered. We therefore select a compact set of complementary vectors by directly maximizing MaxSim coverage:
\begin{equation}
Z(Q)
=
\arg\max_{Z\subseteq\mathcal{V}(Q),\,|Z|\leq M}
\sum_{t=1}^{L}
\max_{\bm{z}\in Z}
\bm{q}_t^\top\bm{z}.
\label{eq:coverage_objective}
\end{equation}
We set the final representation budget to $B=M$, matching the number of vectors in the corresponding static compressed representation. The objective is directly aligned with the final MaxSim scoring function and favors candidates that provide complementary coverage across query tokens. We optimize this objective greedily; the detailed selection procedure and complexity analysis are provided in Appendix~\ref{app:theory_greedy}.

\subsubsection{Page Scoring}
QCR is applied independently to the compact memory of each page, producing a query-specific representation $Z_j(Q)$ for page $P_j$. Its relevance to query $Q$ is computed using the standard \emph{MaxSim} score:
\begin{equation}
S(Q,P_j)
=
\sum_{t=1}^{L}
\max_{\bm{z}\in Z_j(Q)}
\bm{q}_t^\top \bm{z}.
\label{eq:final_score}
\end{equation}
QCR is applied independently to every page in the document collection, and pages are directly ranked according to $S(Q,P_j)$ without requiring an additional reranking stage.

\subsection{Discussion}
\label{sec:discussion}

\paragraph{Q1: How dependent is QCR on the underlying base compressor?}
Our goal is not to reverse arbitrary compression loss, but to preserve a compact amount of within-group variation that can be selectively exploited once the query is observed. In our experiments, we intentionally adopt a simple per-page clustering scheme to isolate the contribution of query-conditioned reconstruction without introducing additional complexity from a sophisticated base compressor. More generally, QCR is compatible with different grouping-based compression strategies, although its effectiveness naturally depends on the variation preserved by the underlying grouping.

\paragraph{Q2: What additional storage and computation does QCR introduce?}
Compared with purely static compression, QCR introduces additional storage for the low-rank residual basis and group-level residual statistics, together with extra query-time computation for residual-aware activation, selective reconstruction, and budgeted MaxSim coverage. These costs are explicitly controlled in our design. All residual-memory components are included in the prescribed byte-level storage budget, and the number of stored groups is adjusted accordingly rather than adding residual memory on top of an equally sized static index. At retrieval time, reconstruction is restricted to the Top-$K$ groups for each query token, while the final representation contains $B=M$ vectors, matching the interaction budget of the corresponding static representation. QCR therefore trades a moderate amount of additional online computation for greater query adaptivity, while remaining substantially more compact and efficient than direct interaction with the Full Index. Detailed storage accounting, latency breakdowns, and scalability analyses are provided in Appendix~\ref{app:Storage}.

\section{Experiments}
\label{sec:experiments}

\subsection{Experimental Setup}
\label{sec:exp_setup}

\textbf{Datasets.}
We evaluate compressed visual document retrieval on ViDoRe v1 \citep{Colpali} and ViDoRe v2 \citep{Vidorev2}, covering visually rich pages with diverse text, tables, figures, and layouts. We further evaluate the downstream impact of retrieval on MMLongBench-Doc \citep{mmlongbench} and LongDocURL \citep{longdocurl}. Using their annotated supporting pages, we report evidence retrieval and QA performance to examine whether retrieval gains under compression translate into better downstream answering.

\textbf{Retrieval Backbones.} We conduct experiments with multiple pretrained multi-vector retrieval models, including jina-3.8B \citep{jina-embeddings}, ColQwen3-4B \citep{Colpali}, and Nemotron ColEmbed-3B \citep{NemotronColEmbedV2}. 

\textbf{Baselines.} We compare against the uncompressed Full Index and representative training-free compression methods, including pruning-based SAP \citep{SAP}, and Visual-Cue-based pruning \citep{visual_cues}; merging-based Semantic Clustering \citep{Light-ColPali} and AnchorFold \citep{AnchorFold}; and the prune-then-merge method Sculpting \citep{Sculpting}. 

\textbf{Implementation Details.}
We use simple per-page clustering as the base compressor, with each group represented by its normalized mean, to isolate the contribution of QCR from additional compressor complexity. All methods are evaluated under matched byte-level storage budgets, including the complete residual memory of QCR. The group number $M$ is determined by the storage budget, the residual rank $r$ by a fixed explained-energy criterion, and we set $B=M$. Reconstruction strength is selected analytically, leaving the per-token reconstruction budget $K$ as the only main retrieval-time hyperparameter; it is calibrated once on a held-out set and fixed thereafter. All embeddings are $\ell_2$-normalized and scored with standard MaxSim. Additional implementation and storage-accounting details are provided in the Appendix~\ref{app:Storage}, while the hyperparameter selection procedure is described in Appendix~\ref{app:parameter_selection}.

\textbf{Evaluation Metrics.}
For visual document retrieval, we report Recall@5 and NDCG@5 retention, defined as the compressed NDCG@5 divided by the Full-Index NDCG@5. We use $\rho$ to denote the byte-level index-storage ratio relative to the Full Index (Appendix~\ref{app:Storage}). For downstream QA, we report QA accuracy and Evidence Recall@5 based on annotated supporting pages.

\subsection{Main Results on Visual Document Retrieval}
\label{sec:main_results}
\begin{figure}[!h]
    \centering
    \includegraphics[width=\linewidth]{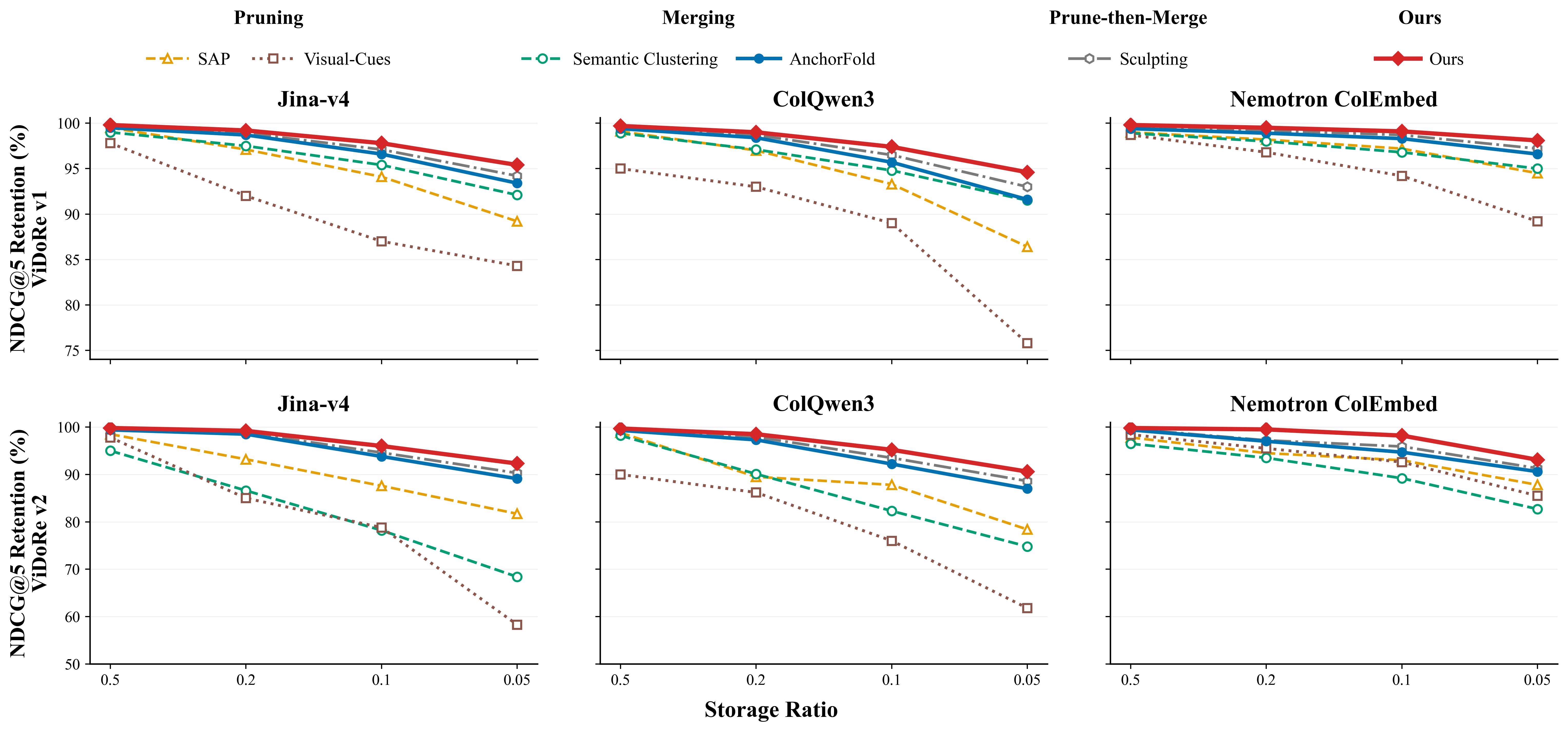}
    \caption{NDCG@5 retention on ViDoRe v1 (top) and ViDoRe v2 (bottom) across three multi-vector retrieval backbones and different storage ratios. Our method consistently achieves higher retention, with the advantage becoming more pronounced under aggressive compression.}
    \label{fig:retention}
\end{figure}

Figure~\ref{fig:retention} compares NDCG@5 retention under different storage ratio $\rho$ on ViDoRe v1 and ViDoRe v2 across three multi-vector retrieval backbones.

Our method consistently achieves the highest NDCG@5 retention across all dataset backbone combinations. While most methods perform similarly under mild compression, the gap widens as the storage ratio decreases. At $\rho$ of $0.1$ and $0.05$, pruning and merging-based methods degrade substantially, whereas our method preserves a larger fraction of the Full-Index performance. The advantage over AnchorFold baseline in our experiments, also increases under stronger compression. This is consistent with our motivation: aggressive compression forces each static representative to summarize increasingly heterogeneous content, whereas query-conditioned reconstruction can selectively recover query-relevant variation from the residual memory. This trend is consistent across all three retrieval backbones and is particularly pronounced on ViDoRe v2. Overall, the results show that query-adaptive reconstruction is most beneficial under aggressive compression, where fixed representations become increasingly insufficient for preserving query-relevant information.

\begin{table}[!h]
\centering
\providecolor{lightblue}{RGB}{220,237,253}
\caption{Recall@5 (\%) on ViDoRe v1 and ViDoRe v2 across three retrieval backbones. All compressed methods are evaluated at a storage ratio of $\rho=0.05$. Bold indicates the best result among compressed methods in each row. Full Index serves as the uncompressed reference.}
\label{tab:recall}
\resizebox{\linewidth}{!}{%
\begin{tabular}{llcccccc>{\columncolor{lightblue}}c}
\toprule
\multirow{2}{*}{\textbf{Dataset}} &
\multirow{2}{*}{\textbf{Backbone}} &
\multicolumn{1}{c}{\textbf{Uncompressed}} &
\multicolumn{2}{c}{\textbf{Pruning}} &
\multicolumn{2}{c}{\textbf{Merging}} &
\multicolumn{1}{c}{\textbf{Prune--Merge}} &
\multicolumn{1}{c}{\textbf{Adaptive}} \\
\cmidrule(lr){3-3} \cmidrule(lr){4-5} \cmidrule(lr){6-7} \cmidrule(lr){8-8} \cmidrule(lr){9-9}
& & Full Index & SAP & Visual-Cues & Sem. Clust. & AnchorFold & Sculpting & Ours \\
\midrule
\multirow{3}{*}{ViDoRe v1} & jina-3.8B & 92.6 & 76.4 & 74.8 & 79.0 & 81.3 & 79.3 & \textbf{85.7} \\
& ColQwen3-4B & 95.1 & 82.9 & 79.3 & 82.5 & 85.0 & 86.1 & \textbf{88.9} \\
& ColEmbed-3B & 96.0 & 83.2 & 81.9 & 84.4 & 86.2 & 86.5 & \textbf{90.1} \\
\midrule
\multirow{3}{*}{ViDoRe v2} & jina-3.8B & 87.3 & 68.2 & 65.8 & 71.7 & 73.2 & 75.0 & \textbf{79.1} \\
& ColQwen3-4B & 92.3 & 71.7 & 68.3 & 72.1 & 77.0 & 78.8 & \textbf{82.6} \\
& ColEmbed-3B & 91.8 & 69.3 & 69.9 & 75.2 & 78.4 & 80.9 & \textbf{84.0} \\
\bottomrule
\end{tabular}%
}
\end{table}
As shown in Table~\ref{tab:recall}, QCR achieves the highest capped Recall@5 among compressed methods in all six settings at $\rho=0.05$. Averaged across the three backbones, the gains over the strongest compression baseline in each setting are 3.6 percentage points on ViDoRe v1 and 3.7 on ViDoRe v2. The largest gain is 4.4 percentage points on ViDoRe v1 with jina-3.8B, where QCR achieves 85.7\% Recall@5 compared with 81.3\% for AnchorFold. Together with the NDCG@5 retention results in Fig.~\ref{fig:retention}, these findings suggest that selectively reconstructing query-relevant information from residual memory helps keep relevant pages in the top five and preserve ranking quality under aggressive compression. Appendix~\ref{app:Experiments} reports results for additional storage ratios.

\subsection{Evidence-Guided Downstream QA}
\label{sec:qa}

We further evaluate whether the benefits of query-conditioned reconstruction extend to downstream question answering with retrieved evidence. To enable a unified analysis across MMLongBench-Doc and LongDocURL, we categorize queries according to their evidence requirements using the supporting-page and task annotations provided by the benchmarks. Specifically, \emph{Single-Evidence} queries rely on a single localized evidence source, while \emph{Multi-Evidence} queries require multiple complementary evidence units. \emph{Cross-Page} queries require supporting evidence distributed across multiple pages, and \emph{Compositional} queries additionally involve comparison, aggregation, numerical reasoning, or multi-step reasoning over the retrieved evidence. These categories capture different forms of evidence complexity rather than a strict difficulty hierarchy. We use the same frozen Qwen2.5-VL-7B-Instruct model \citep{qwenvl} with an identical prompting template and evidence budget \citep{zhouqa}.
For each category, we report Evidence Recall@5 and downstream QA performance.
\begin{table}[!h]
\centering
\providecolor{lightblue}{RGB}{220,237,253}
\caption{Evidence retrieval and downstream QA performance at a storage ratio of $0.05$. ER denotes Evidence Recall@5 and QA denotes answer accuracy, both in percent. Each total is the macro-average over the four evidence categories. Bold and underlined scores indicate the best and second-best compressed methods, respectively. Full Index is the uncompressed reference.}
\label{tab:evidence_requirement}
\resizebox{\linewidth}{!}{%
\begin{tabular}{ccccccccccc}
\toprule
\multirow{2}{*}{\textbf{Method}}
& \multicolumn{2}{c}{\textbf{Single-Evidence}}
& \multicolumn{2}{c}{\textbf{Multi-Evidence}}
& \multicolumn{2}{c}{\textbf{Cross-Page}}
& \multicolumn{2}{c}{\textbf{Compositional}}
& \multicolumn{2}{c}{\textbf{Total}} \\
\cmidrule(lr){2-3}\cmidrule(lr){4-5}\cmidrule(lr){6-7}\cmidrule(lr){8-9}\cmidrule(lr){10-11}
& \textbf{ER} & \textbf{QA}
& \textbf{ER} & \textbf{QA}
& \textbf{ER} & \textbf{QA}
& \textbf{ER} & \textbf{QA}
& \textbf{ER} & \textbf{QA} \\
\midrule
Full Index & 94.1 & 75.3 & 91.0 & 70.8 & 84.3 & 62.9 & 77.8 & 61.7 & 86.8 & 67.7 \\
SAP & 89.1 & 72.1 & 80.3 & \underline{69.2} & 68.2 & 53.9 & 63.8 & 50.2 & 75.4 & 61.4 \\
Visual-Cues & 88.5 & \underline{73.6} & 79.2 & 63.7 & 66.7 & 54.1 & 58.4 & 46.6 & 73.2 & 59.5 \\
Semantic Clustering & 90.6 & 71.5 & 82.9 & 68.0 & 72.1 & 57.7 & 62.9 & 50.1 & 77.1 & 61.8 \\
AnchorFold & 92.0 & 73.1 & 86.1 & 67.3 & 77.2 & 61.1 & 70.0 & 53.0 & 81.3 & 63.6 \\
Sculpting & \underline{92.4} & 73.4 & \underline{87.3} & 68.2 & \underline{79.3} & \underline{61.9} & \underline{72.1} & \underline{54.0} & \underline{82.8} & \underline{64.4} \\
\rowcolor{lightblue}
Ours & \textbf{93.0} & \textbf{74.0} & \textbf{89.4} & \textbf{69.4} & \textbf{82.6} & \textbf{62.0} & \textbf{76.9} & \textbf{56.7} & \textbf{85.5} & \textbf{65.5} \\
\bottomrule
\end{tabular}%
}
\end{table}

As shown in Table~\ref{tab:evidence_requirement}, QCR consistently outperforms all competing compression methods across the four evidence categories. Compared with Sculpting, the strongest retrieval baseline, QCR improves Evidence Recall@5 by 0.6, 2.1, 3.3, and 4.8 percentage points on Single-Evidence, Multi-Evidence, Cross-Page, and Compositional queries, respectively. These increasingly pronounced retrieval gains suggest that query-conditioned reconstruction is particularly beneficial when recovering multiple complementary evidence sources. The downstream QA improvements vary across evidence categories. QCR achieves modest gains of 0.4, 0.2, and 0.1 percentage points over the respective strongest compression baselines on Single-Evidence, Multi-Evidence, and Cross-Page queries, while achieving a more substantial improvement of 2.7 percentage points on Compositional queries. Overall, QCR achieves a Total ER of 85.5 and a Total QA of 65.5, surpassing Sculpting by 2.7 and 1.1 percentage points, respectively. These results suggest that preserving complementary evidence is particularly beneficial for downstream tasks involving compositional reasoning.

\subsection{Fine-Grained Analysis}

\begin{table}[!h]
\centering
\begin{minipage}[t]{0.43\linewidth}
    \centering
    \captionof{table}{Capped Evidence Recall@5 improvement (pp) over the strongest static compression baseline under different storage ratios and query difficulties.}
    \label{tab:compression_difficulty}
    \resizebox{\linewidth}{!}{%
    \begin{tabular}{lcccc}
        \toprule
        Query Type & 0.50 & 0.20 & 0.10 & 0.05 \\
        \midrule
        Single-Evidence & +0.2 & +0.3 & +0.7 & +0.6 \\
        Multi-Evidence (hard) & +0.4 & +0.7 & +1.3 & +2.1 \\
        Cross-Page (hard)   & +0.6 & +1.4 & +2.7 & +3.3 \\
        Compositional   & +0.7 & +1.8 & +2.9 & \textbf{+4.8} \\
        \bottomrule
    \end{tabular}}
\end{minipage}\hfill
\begin{minipage}[t]{0.48\linewidth}
    \centering
    \captionof{table}{NDCG@5 retention (\%) under different levels of page semantic heterogeneity on ViDoRe v2 with ColQwen3 at a storage ratio of $0.10$.}
    \label{tab:heterogeneity}
    \resizebox{\linewidth}{!}{%
    \begin{tabular}{lccc}
        \toprule
        Method & Low & Medium & High \\
        \midrule
        SAP & 93.7 & 88.2 & 81.4 \\
        Visual-Cues & 87.7 & 72.9 & 64.5 \\
        Semantic Clustering & 92.2 & 83.0 & 71.9 \\
        AnchorFold & 96.5 & 93.4 & 87.1 \\
        Sculpting & \underline{97.0} & \underline{94.3} & \underline{89.7} \\
        \rowcolor{lightblue}
        Ours & \textbf{97.4} & \textbf{95.8} & \textbf{92.4} \\
        \bottomrule
    \end{tabular}}
\end{minipage}
\end{table}
Table~\ref{tab:compression_difficulty} reports capped Evidence Recall@5 gains over the strongest static compression baseline across storage ratios and query categories.
Improvements remain modest under mild compression, where static representations preserve most relevant cues, but become substantially larger under tighter storage budgets for complex queries.
Specifically, gains on Single-Evidence queries remain small across all ratios, whereas multi-source queries benefit much more consistently: at $0.05$, QCR achieves gains of $+2.1$ points on Multi-Evidence, $+3.3$ on Cross-Page, and $+4.8$ on Compositional queries.
Overall, query-conditioned reconstruction delivers its strongest advantage when aggressive compression must preserve multiple distinct semantic cues for complex reasoning. To verify that QCR specifically mitigates static merging loss on semantically diverse pages, we quantify page heterogeneity via average residual energy under a shared static clustering,
$H(P)=\frac{1}{N}\sum_{n=1}^{N}\|\bm{e}_n-\bm{c}_{g(n)}\|_2^2$,
where $\bm{c}_{g(n)}$ denotes the static center assigned to $\bm{e}_n$, and partition pages into three equal-sized groups by $H(P)$.
As shown in Table~\ref{tab:heterogeneity}, QCR's margin over Sculpting grows from $0.4$ NDCG@5 retention points on low-heterogeneity pages to $1.5$ on medium-heterogeneity pages and $2.7$ on highly heterogeneous pages.
This aligns with the role of residual memory: static centers suppress more useful variation when compressed groups span diverse semantic content, whereas QCR selectively activates query-relevant variations from residual memory.

\subsection{Efficiency Analysis}
\label{sec:efficiency}
\begin{figure}[!h]
    \centering
    \begin{minipage}[b]{0.4\textwidth}
        \centering
        \includegraphics[width=\linewidth]{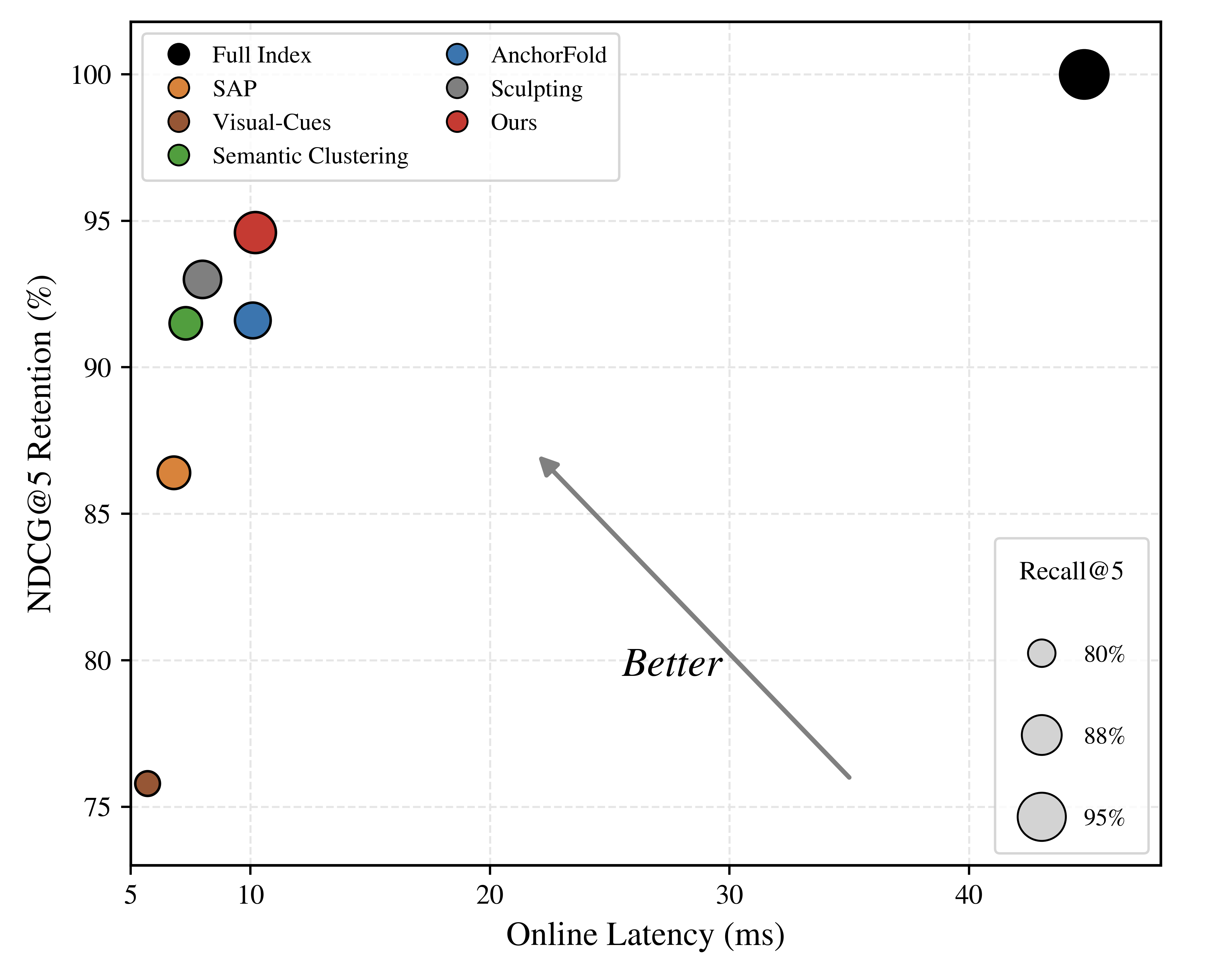}
        \caption{Query-time latency versus retrieval fidelity.}
        \label{fig:efficiency_online}
    \end{minipage}
    \hfill
    \begin{minipage}[b]{0.57\textwidth}
        \centering
        \includegraphics[width=\linewidth]{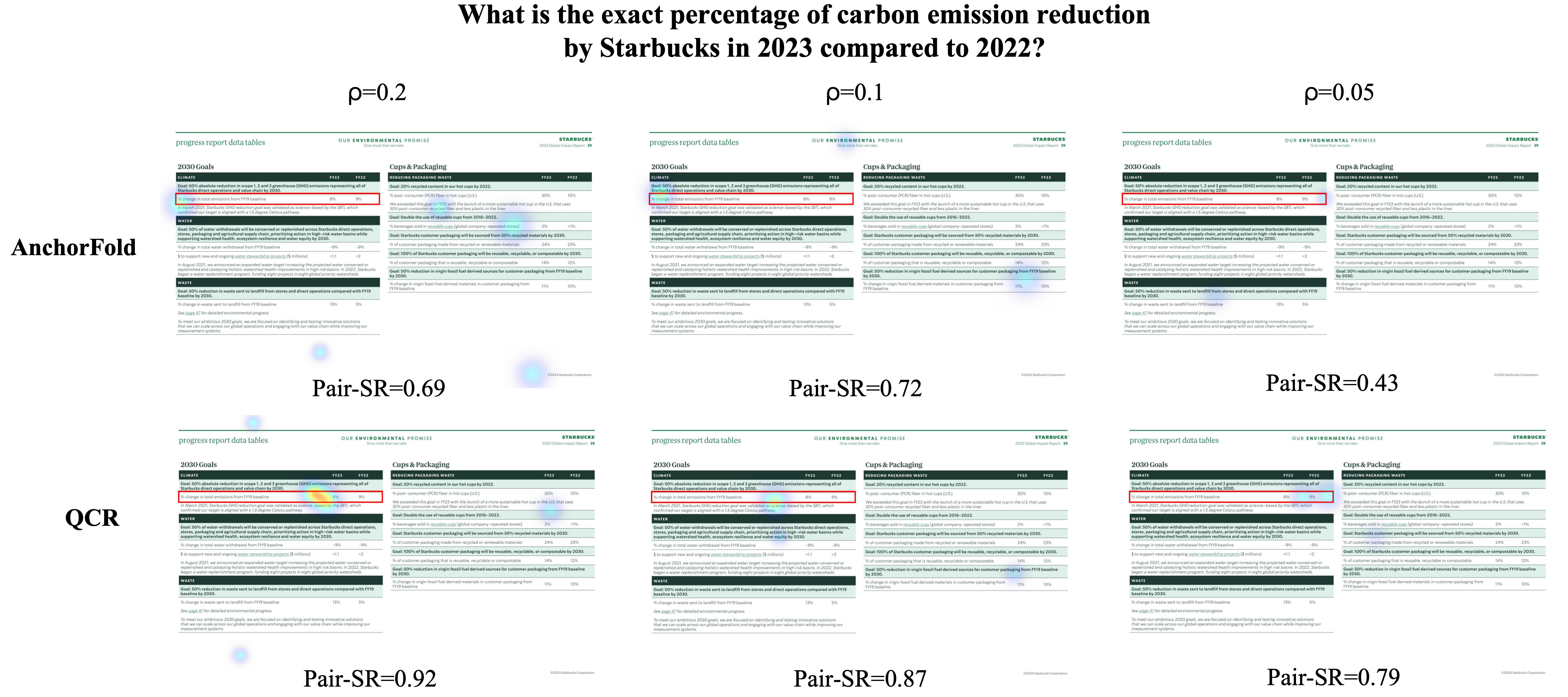}
        \caption{Qualitative comparison of AnchorFold and QCR on a ViDoRe v2 query--page pair across retention ratios. Heatmaps show positive MaxSim contributions, with relevant evidence highlighted in red. Pair-SR measures preservation of the original matching score.}
        \label{fig:qualitative_anchorfold_qcr}
    \end{minipage}
\end{figure}

As shown in Fig.~\ref{fig:efficiency_online}, we evaluate the online efficiency--fidelity trade-off on ViDoRe v1 using ColQwen3-4B at a storage ratio of $0.05$ and the optimal hyperparameter configuration. Static compression methods achieve lower query latency but incur a larger loss in retrieval fidelity under aggressive compression. QCR introduces a moderate amount of query-time computation for query-conditioned reconstruction, increasing latency from 8.0 ms for Sculpting to 10.2 ms. In return, it improves NDCG@5 retention from 93.0\% to 94.6\% and Recall@5 from 86.1\% to 88.9\%. QCR nevertheless remains approximately $4.4\times$ faster than direct interaction with the Full Index, which requires 44.8 ms per query. These results show that QCR occupies a favorable operating point between static compressed representations and the Full Index, trading a limited amount of additional online computation for substantially better retrieval fidelity. 

\begin{table}[!h]
\centering
\providecolor{lightblue}{RGB}{220,237,253}
\caption{Efficiency and retrieval performance on ViDoRe v1 with ColQwen3-4B. Online latency is measured on documents with approximately 200 pages. Bold and underlined values indicate the best and second-best scores, respectively, among compressed methods for each retrieval metric.}
\label{tab:efficiency}
\resizebox{0.92\linewidth}{!}{%
\begin{tabular}{lccccc}
\toprule
Method & Storage & Offline Lat. & Online Lat. & NDCG@5 Ret. (\%) & Recall@5 (\%) \\
\midrule
Full Index & $1.00\times$ & 0.47 s & 44.8 ms & 100.0 & 95.1 \\
SAP & $0.05\times$ & 0.50 s & 6.8 ms & 86.4 & 82.9 \\
Visual-Cues & $0.05\times$ & 0.44 s & 5.7 ms & 75.8 & 79.3 \\
Semantic Clustering & $0.05\times$ & 0.56 s & 7.3 ms & 91.5 & 82.5 \\
AnchorFold & $0.05\times$ & 0.77 s & 10.1 ms & 91.6 & 85.0 \\
Sculpting & $0.05\times$ & 0.70 s & 8.0 ms & \underline{93.0} & \underline{86.1} \\
\rowcolor{lightblue}
Ours & $0.05\times$ & 0.64 s & 10.2 ms & \textbf{94.6} & \textbf{88.9} \\
\bottomrule
\end{tabular}%
}
\end{table}

As shown in Table~\ref{tab:efficiency}, QCR achieves the highest NDCG@5 retention and Recall@5 among all compressed methods at $\rho=0.05$. Compared with Sculpting, the strongest competing baseline, QCR improves NDCG@5 retention from 93.0\% to 94.6\% and Recall@5 from 86.1\% to 88.9\%, while reducing offline indexing time from 0.70 to 0.64~s. These improvements come at the cost of a moderate increase in online latency from 8.0 to 10.2~ms (27.5\%). QCR also outperforms AnchorFold on both retrieval metrics with comparable online latency (10.2 vs.\ 10.1~ms). Relative to the Full Index, QCR achieves a $4.4\times$ query-time speedup while retaining 94.6\% of the original NDCG@5 with only 5\% of the index storage. These results demonstrate that query-conditioned reconstruction improves retrieval fidelity under aggressive compression with limited additional query-time overhead.

\subsection{Qualitative Case Study}
Figure~\ref{fig:qualitative_anchorfold_qcr} compares how AnchorFold and QCR preserve query-relevant matching signals as the document-vector budget decreases. Across the three retention ratios, QCR consistently achieves a higher Pair-SR, indicating better preservation of the original query--page matching score. At $\gamma=0.20$, QCR retains visible positive MaxSim contributions in both marked evidence regions, whereas AnchorFold preserves contributions mainly in the lower region. Under stronger compression, QCR continues to retain query-relevant responses at $\gamma=0.10$ and $0.05$, while the corresponding signals under AnchorFold become substantially weaker. These examples illustrate how query-conditioned reconstruction can preserve fine-grained matching signals that are attenuated by static compression.
More challenging cases are provided in the Appendix \ref{app:qualitative}.

\section{Related Work}
Visual document retrieval aims to interpret information from documents whose semantics are jointly expressed through text, tables, figures, charts, and spatial layout \citep{benchmarking,survey,survey2}. 
Early document understanding systems often rely on OCR to first convert page images into text and then apply text-based retrieval or language models to the recognized content \citep{index_compression,CDPruner,document_ocr}. While effective for text-dominant documents, such pipelines can lose information that is difficult to express through plain text alone, including layout relationships, visual grouping, table structure, figure content, and other spatial cues \citep{Token_pruning,survey}. 
Moreover, OCR errors may propagate to subsequent retrieval and reasoning stages. 
Recent vision-language models \cite{clip,Internvl,mplug-docowl2} instead encode document pages directly from pixels, allowing textual content and visual structure to be represented in a shared semantic space \citep{hu2025mplug,duan2025docopilot}. This visual-first paradigm has become increasingly important for understanding visually rich documents containing heterogeneous and interleaved modalities.

Long and visually complex documents pose an additional challenge because the evidence required for a query is often sparse and distributed across multiple pages \citep{xu2025llama,zhu2022towards,wang2025multimodal}. Directly processing the entire document with a multimodal large language model \citep{qwen3,llava} is therefore computationally expensive and may introduce substantial irrelevant context. A common solution is to first retrieve a small set of query-relevant pages and then perform downstream reasoning over the retrieved evidence. Recent visual document retrieval frameworks, represented by ColPali \citep{Colpali}, encode each page into multiple localized visual embeddings and employ late interaction with query-token embeddings for fine-grained matching \citep{Colbert,ColParse}. Such multi-vector representations preserve localized visual and spatial evidence and provide an effective retrieval interface for downstream document question answering and long-document reasoning.
Despite their strong fine-grained retrieval capability, multi-vector representations incur substantial storage and computation costs because each page may be represented by hundreds or even thousands of embeddings \citep{Nv-embed,jina-embeddings}. A growing body of work therefore seeks to reduce the document-side representation budget while preserving the benefits of late interaction. Pruning-based methods remove redundant or low-importance embeddings according to attention, saliency, structural importance, token redundancy, or other document-side relevance signals \citep{Light-ColPali,SAP}. These methods preserve the original form of the retained vectors, but information associated with discarded embeddings becomes unavailable at retrieval time, which can be problematic under aggressive compression. Another line of work reduces the representation budget by merging multiple embeddings into a smaller set of representatives \citep{Token-Importance,reducing}. Typical strategies include spatial pooling, semantic clustering, hierarchical merging, and structure-aware aggregation \citep{ReinPool,layout}. For example, AnchorFold \citep{AnchorFold} retains representative anchor vectors and aggregates surrounding embeddings around the anchors. Compared with hard pruning, merging allows information from multiple original embeddings to contribute to a compressed representation, but a fixed representative must summarize the semantic variation within its group, potentially averaging out fine-grained query-relevant information as compression becomes more aggressive. 
Moreover, several approaches seek to combine pruning and aggregation, such as Sculpting \citep{Sculpting}, which first prunes less informative visual patches and then merges similar remaining patches.

\section{Conclusion}
\label{sec:conclusion}

We presented Query-Conditioned Reconstruction (QCR), a training-free framework for query-adaptive compressed visual document retrieval. Instead of committing to a fixed page representation during indexing, QCR preserves compact low-rank residual variation and selectively instantiates query-specific vectors at retrieval time. Together with budgeted MaxSim coverage, this enables the compressed representation to retain complementary query-relevant signals under a fixed interaction budget. Experiments across multiple retrieval encoders and benchmarks show that QCR better preserves Full-Index retrieval quality under aggressive compression, with consistent gains in page retrieval, evidence recovery, and downstream long-document QA. These results highlight the benefit of deferring part of the representation decision until the query is observed, rather than relying solely on static compressed representations.

\subsection*{AI use statement}
In this work, we did not use generative AI tools for any task that requires disclosure under the ICLR~2027 AI Policy. Research ideation, method design, theoretical derivations, and the substantive implementation of QCR were all carried out by the human authors. The remaining required-disclosure categories (e.g. studies involving human subjects) are not applicable to this work. We did use generative AI tools for one recommended-disclosure task: light editing of the manuscript for grammar, phrasing, and typographical corrections. We have reviewed all AI-assisted edits and verified that they preserve the intended technical content. We also note that several benchmarks used for evaluation (Section~\ref{sec:exp_setup}) may internally invoke LLM-based verification such as LLM-as-a-judge as part of their officially released protocols; we run each benchmark under its standard protocol without modification, so any such LLM usage is inherited from the benchmark rather than introduced by our method. We take full responsibility for the final content of this work, including all text, claims, and artifacts.

\subsection*{Reproducibility statement}
Section~\ref{sec:exp_setup} and Appendix~\ref{app:parameter_selection} describe the training pipeline and list every hyperparameter used in the main and ablation runs. Section~\ref{sec:exp_setup} specify the evaluation protocol, including sampling settings and per-benchmark metrics. All datasets and benchmarks used in this work are publicly available and cited at first use. The theoretical claim behind the greedy selection is stated and proved in Appendix~\ref{app:theory_greedy}.

\bibliography{iclr2027_conference}
\bibliographystyle{iclr2027_conference}

\appendix
\newpage

\section{Appendix}

\subsection{Exact Cosine Oracle for Normalized Reconstruction}
\label{app:cosine_oracle}

The main formulation uses a closed-form cosine-aware score for efficient group activation and reconstruction. In this section, we define the corresponding exact optimization problem under the normalized retrieval geometry and use it as an oracle for analysis. Importantly, this oracle is not used during inference; it serves only to quantify how closely the efficient closed-form surrogate approximates the exact cosine objective.

\paragraph{Normalized feasible region.}
Recall that the pre-normalization residual region of group $G_i$ is
\begin{equation}
\mathcal{E}_i=
\left\{
\bm{c}_i+\bm{U}\bm{\Lambda}_i^{1/2}\bm{a}
:\|\bm{a}\|_2\leq\tau_i
\right\}.
\label{eq:oracle_unnormalized_region}
\end{equation}
Since late-interaction retrieval operates on normalized embeddings, the actual set of attainable retrieval vectors is the radial projection of $\mathcal{E}_i$ onto the unit sphere:
\begin{equation}
\overline{\mathcal{E}}_i=
\left\{
\frac{
\bm{c}_i+\bm{U}\bm{\Lambda}_i^{1/2}\bm{a}
}{
\left\|
\bm{c}_i+\bm{U}\bm{\Lambda}_i^{1/2}\bm{a}
\right\|_2
}
:
\|\bm{a}\|_2\leq\tau_i
\right\}.
\label{eq:oracle_normalized_region}
\end{equation}
Thus, while the pre-normalized reconstruction belongs to $\mathcal{E}_i$, the vector actually used by MaxSim belongs to $\overline{\mathcal{E}}_i$. We therefore interpret document-supported reconstruction in terms of this normalized feasible region rather than the translated ellipsoid itself.

\paragraph{Exact cosine oracle.}
For a normalized query token $\bm{q}_t$, we define the exact cosine potential of group $G_i$ as the maximum similarity attainable by any vector in $\overline{\mathcal{E}}_i$:
\begin{equation}
h_i^{\mathrm{oracle}}(\bm{q}_t)
=
\max_{\|\bm{a}\|_2\leq\tau_i}
\bm{q}_t^\top
\frac{
\bm{c}_i+\bm{U}\bm{\Lambda}_i^{1/2}\bm{a}
}{
\left\|
\bm{c}_i+\bm{U}\bm{\Lambda}_i^{1/2}\bm{a}
\right\|_2
}.
\label{eq:exact_cosine_oracle}
\end{equation}
Unlike the unnormalized ellipsoidal support function, Eq.~\ref{eq:exact_cosine_oracle} is defined directly in the same cosine geometry used by the final MaxSim scorer. It therefore provides an exact reference for the maximum query alignment supported by the stored residual region.

The corresponding oracle reconstruction is
\begin{equation}
\bm{a}_i^{*}(\bm{q}_t)
=
\arg\max_{\|\bm{a}\|_2\leq\tau_i}
\bm{q}_t^\top
\operatorname{norm}
\left(
\bm{c}_i+\bm{U}\bm{\Lambda}_i^{1/2}\bm{a}
\right),
\qquad
\bm{z}_i^{\mathrm{oracle}}(\bm{q}_t)
=
\operatorname{norm}
\left(
\bm{c}_i+
\bm{U}\bm{\Lambda}_i^{1/2}
\bm{a}_i^{*}(\bm{q}_t)
\right).
\label{eq:oracle_reconstruction}
\end{equation}
By construction, $\bm{z}_i^{\mathrm{oracle}}(\bm{q}_t)\in\overline{\mathcal{E}}_i$ and directly maximizes the cosine similarity used during retrieval.

\paragraph{Numerical evaluation of the oracle.}
Eq.~\ref{eq:exact_cosine_oracle} is a low-dimensional constrained optimization problem because $\bm{a}\in\mathbb{R}^{r}$ with $r\ll d$. We nevertheless avoid solving it during retrieval because doing so independently for every query token and compressed group would introduce substantial online optimization overhead. Instead, we evaluate the oracle only for diagnostic experiments in the supplementary analysis.

For a candidate value $\gamma\in[0,1]$, testing whether a cosine similarity of at least $\gamma$ is attainable can be written as the feasibility problem
\begin{equation}
\|\bm{a}\|_2\leq\tau_i,
\qquad
\bm{q}_t^\top\bm{x}(\bm{a})
\geq
\gamma\|\bm{x}(\bm{a})\|_2,
\qquad
\bm{x}(\bm{a})
=
\bm{c}_i+\bm{U}\bm{\Lambda}_i^{1/2}\bm{a}.
\label{eq:oracle_feasibility}
\end{equation}
For fixed non-negative $\gamma$, these constraints form a second-order-cone feasibility problem. We therefore obtain $h_i^{\mathrm{oracle}}(\bm{q}_t)$ to numerical precision by bisection over $\gamma$, solving the corresponding low-dimensional feasibility problem at each step. This procedure provides a global reference for the normalized cosine objective while remaining practical for offline analysis.

\paragraph{Relation to the closed-form cosine-aware surrogate.}
Directly evaluating Eq.~\ref{eq:exact_cosine_oracle} for every group would be unnecessarily expensive at query time. The main method therefore uses the first-order cosine-aware approximation
\begin{equation}
\bar h_i(\bm{q}_t)
=
\bm{q}_t^\top\bm{\mu}_i
+
\frac{\tau_i}{\|\bm{c}_i\|_2}
\sqrt{
\bm{q}_t^\top
\bm{P}_i\bm{U}\bm{\Lambda}_i
\bm{U}^\top\bm{P}_i\bm{q}_t
},
\qquad
\bm{P}_i=\bm{I}-\bm{\mu}_i\bm{\mu}_i^\top,
\label{eq:oracle_surrogate}
\end{equation}
which is obtained by linearizing normalized similarity around the static representative $\bm{\mu}_i$. The projector $\bm{P}_i$ removes the radial component of the perturbation, which does not affect the normalized direction to first order, and retains the residual directions that can change cosine similarity.

We use the exact oracle only to evaluate the quality of this approximation. In particular, we measure the overlap between the Top-$K$ groups selected by $\bar h_i(\bm{q}_t)$ and those selected by $h_i^{\mathrm{oracle}}(\bm{q}_t)$:
\begin{equation}
\operatorname{Overlap@}K
=
\frac{
\left|
\mathcal{I}_t^{\mathrm{sur}}
\cap
\mathcal{I}_t^{\mathrm{oracle}}
\right|
}{K},
\label{eq:oracle_overlap}
\end{equation}
where $\mathcal{I}_t^{\mathrm{sur}}$ and $\mathcal{I}_t^{\mathrm{oracle}}$ denote the Top-$K$ groups according to the surrogate and exact cosine oracle, respectively. We additionally compare the resulting retrieval performance when group activation is performed using the two scores. High selection overlap and similar retrieval accuracy indicate that the closed-form score captures the group ordering induced by the exact normalized objective while avoiding iterative optimization at retrieval time.

\paragraph{Trust-Radius Estimation}
\label{app:trust_radius}

We provide additional details on the estimation of the group-specific trust radius $\tau_i$ used in query-conditioned reconstruction. Recall that for each original vector $\bm{e}_n\in G_i$, its residual relative to the group center is $\bm{r}_n=\bm{e}_n-\bm{c}_i$, and its coordinate in the shared residual subspace is $\bm{a}_n=\bm{U}^{\top}\bm{r}_n$.

Since different residual directions may exhibit different levels of variation, we normalize the residual coordinates using the group-specific second-order statistics:
\begin{equation}
\widetilde{\bm{a}}_n=(\bm{\Lambda}_i+\epsilon\bm{I})^{-1/2}\bm{U}^{\top}\bm{r}_n,\qquad n\in G_i,
\label{eq:appendix_whitened_residual}
\end{equation}
where $\epsilon$ is a small constant for numerical stability. The norm $\|\widetilde{\bm{a}}_n\|_2$ measures the magnitude of each residual after accounting for the anisotropic variation of the group.

We then define the trust radius as a fixed quantile of these normalized residual magnitudes:
\begin{equation}
\tau_i=\operatorname{Quantile}_{\alpha}\left(\left\{\|\widetilde{\bm{a}}_n\|_2\,:\,n\in G_i\right\}\right),
\label{eq:appendix_trust_radius}
\end{equation}
where $\alpha$ is a global quantile level shared across all groups. Thus, $\tau_i$ is estimated directly from the empirical residual distribution of group $G_i$, rather than treated as an independently tuned parameter.

This construction adapts the reconstruction range to the local variability of each group. Groups with broader residual distributions permit larger query-conditioned movements, whereas compact groups impose tighter constraints. As a result, the reconstructed vectors remain within semantic variations supported by the indexed page rather than moving arbitrarily toward the query.

\subsection{Greedy Optimization for Budgeted MaxSim Coverage}
\label{app:theory_greedy}

We provide additional details on the greedy optimization used to construct the final query-specific representation. After query-relevant group activation and conditioned reconstruction, the candidate pool for a query $Q=\{\bm{q}_t\}_{t=1}^{L}$ is $\mathcal{V}(Q)=\{\bm{\mu}_i\}_{i=1}^{M}\cup\{\bm{z}_i(\bm{q}_t)\mid i\in\mathcal{I}_t,\ t=1,\ldots,L\}$,
where $\mathcal{I}_t$ contains the Top-$K$ groups activated for query token $\bm{q}_t$. The pool therefore contains both static group representatives and query-conditioned candidates. Since retaining all candidates would increase the subsequent late-interaction cost, we select at most $B$ vectors by maximizing the MaxSim coverage objective
\begin{equation}
F(Z)=\sum_{t=1}^{L}\max_{\bm{z}\in Z}\bm{q}_t^{\top}\bm{z},
\qquad
Z\subseteq\mathcal{V}(Q),\quad |Z|\leq B.
\label{eq:appendix_coverage}
\end{equation}

A simple alternative would be to rank candidates by their individual query similarity and retain the Top-$B$ vectors. However, this strategy does not account for redundancy: several highly ranked candidates may all correspond to the same query token or semantic aspect, while other query concepts remain uncovered. The objective in Eq.~\ref{eq:appendix_coverage} instead evaluates candidates jointly and favors complementary vectors that improve the best available match for different query tokens.

Let $s_t(Z)$ denote the current coverage of query token $\bm{q}_t$. Since all query and candidate vectors are normalized, their inner products lie in $[-1,1]$; we therefore initialize $s_t(\emptyset)=-1$. For a candidate $\bm{v}\notin Z$, its marginal coverage gain is
\begin{equation}
\Delta(\bm{v}\mid Z)
=
\sum_{t=1}^{L}
\left[
\max\left\{s_t(Z),\bm{q}_t^{\top}\bm{v}\right\}
-s_t(Z)
\right].
\label{eq:appendix_marginal_gain}
\end{equation}
Starting from $Z=\emptyset$, we repeatedly add the candidate with the largest marginal gain and update the per-token coverage scores. The procedure terminates after $B$ vectors have been selected or when no remaining candidate provides additional coverage. Intuitively, once a query token is already well covered, another vector matching the same token contributes little additional gain, whereas a candidate that improves a poorly covered query token is favored. This diminishing-return property encourages semantic complementarity in the selected representation.

\begin{algorithm}[t]
\caption{Greedy Budgeted MaxSim Coverage}
\label{alg:greedy_coverage}
\begin{algorithmic}[1]
\REQUIRE Query embeddings $Q=\{\bm{q}_t\}_{t=1}^{L}$, candidate pool $\mathcal{V}(Q)$, budget $B$
\STATE $Z\leftarrow\emptyset$
\STATE $s_t\leftarrow -1$ for all $t=1,\ldots,L$
\STATE Precompute $A_{t,v}=\bm{q}_t^{\top}\bm{v}$ for all $\bm{v}\in\mathcal{V}(Q)$
\FOR{$b=1,\ldots,B$}
    \STATE $\bm{v}^{*}\leftarrow\arg\max_{\bm{v}\in\mathcal{V}(Q)\setminus Z}\sum_{t=1}^{L}\left[\max\{s_t,A_{t,v}\}-s_t\right]$
    \IF{$\Delta(\bm{v}^{*}\mid Z)\leq 0$}
        \STATE \textbf{break}
    \ENDIF
    \STATE $Z\leftarrow Z\cup\{\bm{v}^{*}\}$
    \STATE $s_t\leftarrow\max\{s_t,A_{t,v^{*}}\}$ for all $t$
\ENDFOR
\RETURN $Z$
\end{algorithmic}
\end{algorithm}

The greedy procedure also admits an efficient implementation. Let $C=|\mathcal{V}(Q)|\leq M+LK$ denote the number of candidates. We first compute the query--candidate similarity matrix once, which requires $O(LCd)$ operations. Subsequent greedy iterations operate only on this precomputed $L\times C$ matrix, requiring $O(BLC)$ scalar operations in total and avoiding repeated $d$-dimensional similarity computation. The selected representation contains at most $B$ vectors, so the subsequent MaxSim interaction operates on a substantially smaller representation than the full candidate pool.

The coverage objective is a sum of per-token maximum-similarity functions and exhibits diminishing returns under the cardinality constraint. After shifting the objective by the constant lower bound induced by normalized cosine similarities, it is a monotone submodular set function. Consequently, the standard greedy procedure provides the usual $(1-1/e)$ approximation guarantee for the corresponding cardinality-constrained maximization problem. More importantly in our setting, the greedy objective is directly aligned with the downstream MaxSim scoring rule: the vectors retained during compression are selected according to the same notion of complementary query-token coverage used during retrieval.

\subsection{Storage Accounting}
\label{app:Storage}
We compare all compression methods under matched total index storage rather than matched retained-vector counts. Let a page contain $N$ original embeddings in $\mathbb{R}^{d}$. The Full Index therefore stores $Nd$ scalar values for this page. QCR stores $M$ group centers $\{\bm{c}_i\}_{i=1}^{M}$, a shared residual basis $\bm{U}\in\mathbb{R}^{d\times r}$, group-specific residual statistics $\lambda_i\in\mathbb{R}^{r}$, and one trust radius $\tau_i$ for each group. Accordingly, the number of stored scalar values for one page is
\begin{equation}
S_{\mathrm{QCR}}
=
Md + dr + Mr + M,
\label{eq:qcr_storage}
\end{equation}
whereas the Full Index requires $S_{\mathrm{Full}}=Nd$. When all components are stored using the same numerical precision, the corresponding per-page storage ratio is
$\rho_{\mathrm{QCR}}=\frac{Md+dr+Mr+M}{Nd}$.
The normalized group representatives used during retrieval are computed directly from the stored centers and therefore do not require additional index storage. For dataset-level reporting, we compute the storage ratio from the total serialized retrieval-time index size across all pages,
\begin{equation}
\rho
=
\frac{\sum_j \operatorname{Bytes}(M_j)}
{\sum_j \operatorname{Bytes}(E_j)},
\label{eq:dataset_storage_ratio}
\end{equation}
where $\operatorname{Bytes}(M_j)$ includes every tensor required by QCR at retrieval time. For each target storage ratio, we adjust the number of groups $M$ such that the resulting total index size matches the prescribed storage budget as closely as possible. Importantly, the auxiliary residual memory is included in this budget rather than added on top of an equal number of retained vectors. The same accounting principle is applied to competing methods: all method-specific auxiliary index components required at retrieval time are included whenever applicable. Thus, comparisons at a given storage ratio reflect approximately equal total index memory rather than equal numbers of compressed representatives.

\subsection{Hyperparameter Selection}
\label{app:parameter_selection}

QCR contains several quantities that control storage capacity and query-time computation. Rather than tuning all of them for retrieval performance, we determine most quantities directly from the target storage budget or the statistics of the indexed page. Specifically, $M$ is storage-determined, $r$ is selected by residual explained energy, $B$ is tied to $M$, and the reconstruction strength is optimized analytically for each query--group pair. Consequently, $K$ is the only main retrieval-time hyperparameter requiring validation-based calibration. We detail each choice below. 

\begin{table}[!h]
\centering
\caption{Determination of the main quantities used by QCR.}
\label{tab:parameter_determination}
\begin{tabular}{lll}
\toprule
Quantity & Role & Determination \\
\midrule
$M$ & Groups per page & Target storage budget $\rho$ \\
$r$ & Residual rank & Explained residual energy $\eta$ \\
$K$ & Groups reconstructed per token & Held-out one-SE calibration \\
$B$ & Final representation budget & $B=M$ \\
$\beta$ & Reconstruction strength & Per-query analytic optimum \\
\bottomrule
\end{tabular}
\end{table}

Consider a page containing $N$ original vectors in $\mathbb{R}^{d}$. The Full Index stores $S_{\mathrm{Full}} = Nd$ scalar values. For a page compressed into $M$ groups with residual rank $r$, QCR stores $M$ group centers, a shared residual basis $\bm{U}\in\mathbb{R}^{d\times r}$, $M$ residual-variation vectors $\lambda_i\in\mathbb{R}^{r}$, and $M$ trust radii. Baed on Eq .\ref{eq:qcr_storage}, the largest admissible number of groups has the closed form
\begin{equation}
M
=
\left\lfloor
\frac{\rho Nd-dr}{d+r+1}
\right\rfloor.
\label{eq:app_group_budget}
\end{equation}
We additionally restrict $1\leq M\leq N$. Thus, $M$ is not selected according to retrieval accuracy: increasing the target storage ratio automatically permits more groups, whereas a more restrictive budget reduces $M$. In our adaptive-rank implementation, $r$ depends on the residual spectrum produced by the grouping and therefore weakly depends on $M$. We resolve this coupling deterministically. For each candidate group count $M$, we construct the corresponding groups, compute the residual spectrum, determine $r(M)$ using the explained-energy rule described below, and evaluate the actual storage $S_{\mathrm{QCR}}(M,r(M))$. We then select the largest $M$ satisfying
\begin{equation}
M^{*}
=
\max
\left\{
M:
S_{\mathrm{QCR}}(M,r(M))
\leq
\rho Nd
\right\}.
\label{eq:app_adaptive_group_budget}
\end{equation}
This procedure is performed only during offline index construction and guarantees that the residual memory is included within, rather than added on top of, the prescribed storage budget.

\paragraph{Residual Rank from Explained Energy}
The residual rank controls how much within-group variation is retained by the shared low-rank basis. Instead of selecting $r$ according to downstream retrieval accuracy, we determine it directly from the residual spectrum. Let $\bm{R}
=
[\bm{r}_1,\ldots,\bm{r}_N]$ denote the residual matrix and let $\sigma_1\geq\sigma_2\geq\cdots$ be its singular values. Given a fixed explained-energy threshold $\eta$, we choose the smallest rank satisfying:
\begin{equation}
r
=
\min
\left\{
r':
\frac{\sum_{k=1}^{r'}\sigma_k^2}
{\sum_{k}\sigma_k^2}
\geq
\eta
\right\}.
\label{eq:app_adaptive_rank}
\end{equation}
We use the same global threshold $\eta$ for all pages, storage ratios, datasets, and retrieval encoders. This allows pages with simple residual structure to use a smaller basis, while pages exhibiting richer within-group variation retain additional residual directions. Importantly, $\eta$ controls reconstruction fidelity in the residual space and is not tuned against retrieval metrics.

\paragraph{Storage-Aligned Final Representation Budget}

After query-conditioned reconstruction, the candidate pool contains both static representatives and reconstructed vectors. Although this pool may hold up to \(M+LK\) candidates, retaining all of them would inflate the subsequent late-interaction cost. We therefore cap the final query-specific representation at \(B=M\), ensuring \(|Z(Q)|\leq M\). This aligns the final interaction budget with the number of representatives allowed by the underlying compressed page representation. Consequently, QCR changes which vectors are instantiated for the realized query rather than increasing the number of vectors passed to the final MaxSim scorer. It also eliminates \(B\) as an independently tuned hyperparameter and enables a controlled comparison with static compressed representations.

\paragraph{Query-Adaptive Reconstruction Strength}
Rather than using a globally tuned reconstruction strength, we determine the movement magnitude independently for each selected query--group pair. Let \(\bm{v}_i(\bm{q}_t)\) denote the feasible residual reconstruction direction for group \(G_i\) and query token \(\bm{q}_t\), scaled so that the full update remains within the group-specific residual region. We parameterize the reconstructed vector as
\begin{equation}
\bm{z}_i(\beta,\bm{q}_t)
=
\operatorname{norm}
\bigl(
\bm{c}_i+
\beta\bm{v}_i(\bm{q}_t)
\bigr),
\qquad
0\leq\beta\leq1,
\label{eq:app_beta_parameterization}
\end{equation}
and select \(\beta\) by maximizing the cosine alignment with the current query token, i.e.,
\(\beta_i^{*}(\bm{q}_t)
=
\arg\max_{\beta\in[0,1]}
\bm{q}_t^\top
\bm{z}_i(\beta,\bm{q}_t)\).

This one-dimensional problem admits a closed-form candidate solution. With
\(A=\bm{q}_t^\top\bm{c}_i\),
\(B_q=\bm{q}_t^\top\bm{v}_i\),
\(C=\|\bm{c}_i\|_2^2\),
\(D=\bm{c}_i^\top\bm{v}_i\),
\(E=\|\bm{v}_i\|_2^2\),
the cosine objective and its interior stationary point are
\begin{equation}
f(\beta)
=
\frac{A+\beta B_q}
{\sqrt{C+2\beta D+\beta^2E}},
\qquad
\beta_0
=
\frac{AD-B_qC}
{B_qD-AE}.
\label{eq:app_beta_cosine_stationary}
\end{equation}
We evaluate \(f(\beta)\) at \(\beta=0\), \(\beta=1\), and \(\beta=\beta_0\) whenever \(\beta_0\in(0,1)\), and choose the candidate with the highest cosine similarity:
\(\beta_i^{*}(\bm{q}_t)
=
\arg\max_{\beta\in\{0,1,\beta_0\}\cap[0,1]}
f(\beta)\).
Thus, the reconstruction strength adapts automatically to each query--group pair without introducing an additional validation-tuned parameter. The constraint \(0\leq\beta\leq1\) ensures that the update does not exceed the document-supported reconstruction range defined for the group.

\subsection{Supplementary Experiments}
\label{app:Experiments}
\paragraph{Recall}
Tables~\ref{tab:recall_rho050}--\ref{tab:recall_rho010} report capped Recall@5 (\%) at storage ratios of $0.50$, $0.20$, and $0.10$. Our method remains competitive under mild compression and achieves the best performance across all datasets and backbones at a storage ratio of $0.10$.
\begin{table}[!htbp]
\centering
\caption{Recall@5 (\%) at a storage ratio of $0.50$.}
\label{tab:recall_rho050}
\resizebox{\linewidth}{!}{%
\begin{tabular}{llccccccc}
\toprule
Dataset & Backbone & Full Index & SAP & Visual-Cues & Sem. Clust. & AnchorFold & Sculpting & Ours \\
\midrule
\multirow{3}{*}{ViDoRe v1} & jina-3.8B & 92.6 & 90.8 & 90.2 & 91.2 & 91.6 & 91.9 & \textbf{92.1} \\
& ColQwen3-4B & 95.1 & 93.8 & 93.3 & 94.3 & 94.4 & 94.7 & \textbf{94.8} \\
& ColEmbed-3B & 96.0 & 94.9 & 94.5 & 95.2 & 95.4 & 95.4 & \textbf{95.8} \\
\midrule
\multirow{3}{*}{ViDoRe v2} & jina-3.8B & 87.3 & 84.8 & 84.0 & 85.3 & 85.9 & \textbf{86.5} & 86.1 \\
& ColQwen3-4B & 92.3 & 88.5 & 87.7 & 89.0 & 89.6 & 89.8 & \textbf{90.2} \\
& ColEmbed-3B & 91.8 & 90.0 & 89.3 & 90.1 & \textbf{90.7} & 91.1 & \textbf{90.7} \\
\bottomrule
\end{tabular}%
}
\end{table}

\begin{table}[!htbp]
\centering
\caption{Recall@5 (\%) at a storage ratio of $0.20$.}
\label{tab:recall_rho020}
\resizebox{\linewidth}{!}{%
\begin{tabular}{llccccccc}
\toprule
Dataset & Backbone & Full Index & SAP & Visual-Cues & Sem. Clust. & AnchorFold & Sculpting & Ours \\
\midrule
\multirow{3}{*}{ViDoRe v1} & jina-3.8B & 92.6 & 86.8 & 85.6 & 88.3 & 89.9 & 89.6 & \textbf{90.2} \\
& ColQwen3-4B & 95.1 & 89.3 & 88.4 & 90.5 & 91.7 & \textbf{92.2} & 91.4 \\
& ColEmbed-3B & 96.0 & 91.7 & 90.2 & 92.1 & 93.1 & 93.5 & \textbf{94.1} \\
\midrule
\multirow{3}{*}{ViDoRe v2} & jina-3.8B & 87.3 & 79.1 & 76.3 & 80.5 & 82.6 & 82.8 & \textbf{84.6} \\
& ColQwen3-4B & 92.3 & 82.4 & 82.3 & 84.8 & 87.2 & 86.4 & \textbf{87.8} \\
& ColEmbed-3B & 91.8 & 84.6 & 83.0 & 86.2 & 87.4 & \textbf{89.4} & 88.9 \\
\bottomrule
\end{tabular}%
}
\end{table}

\begin{table}[!htbp]
\centering
\caption{Recall@5 (\%) at a storage ratio of $0.10$.}
\label{tab:recall_rho010}
\resizebox{\linewidth}{!}{%
\begin{tabular}{llccccccc}
\toprule
Dataset & Backbone & Full Index & SAP & Visual-Cues & Sem. Clust. & AnchorFold & Sculpting & Ours \\
\midrule
\multirow{3}{*}{ViDoRe v1} & jina-3.8B & 92.6 & 82.0 & 80.6 & 83.7 & 85.3 & 86.0 & \textbf{87.6} \\
& ColQwen3-4B & 95.1 & 85.0 & 83.6 & 87.0 & 88.8 & 89.7 & \textbf{91.2} \\
& ColEmbed-3B & 96.0 & 86.8 & 85.4 & 88.1 & 90.1 & 91.0 & \textbf{92.4} \\
\midrule
\multirow{3}{*}{ViDoRe v2} & jina-3.8B & 87.3 & 73.3 & 71.7 & 75.6 & 77.0 & 78.8 & \textbf{81.5} \\
& ColQwen3-4B & 92.3 & 76.2 & 74.1 & 78.8 & 81.0 & 82.3 & \textbf{85.0} \\
& ColEmbed-3B & 91.8 & 77.8 & 77.3 & 81.2 & 83.2 & 84.7 & \textbf{87.0} \\
\bottomrule
\end{tabular}%
}
\end{table}

\paragraph{Ablation Study}
We progressively add the main components of QCR to examine their individual contributions. Starting from a Static Centroid baseline with the same group assignments, we introduce query-conditioned reconstruction, residual-aware group selection, and budgeted MaxSim coverage in sequence.
\begin{figure}[!h]
    \centering
    \includegraphics[width=0.8\linewidth]{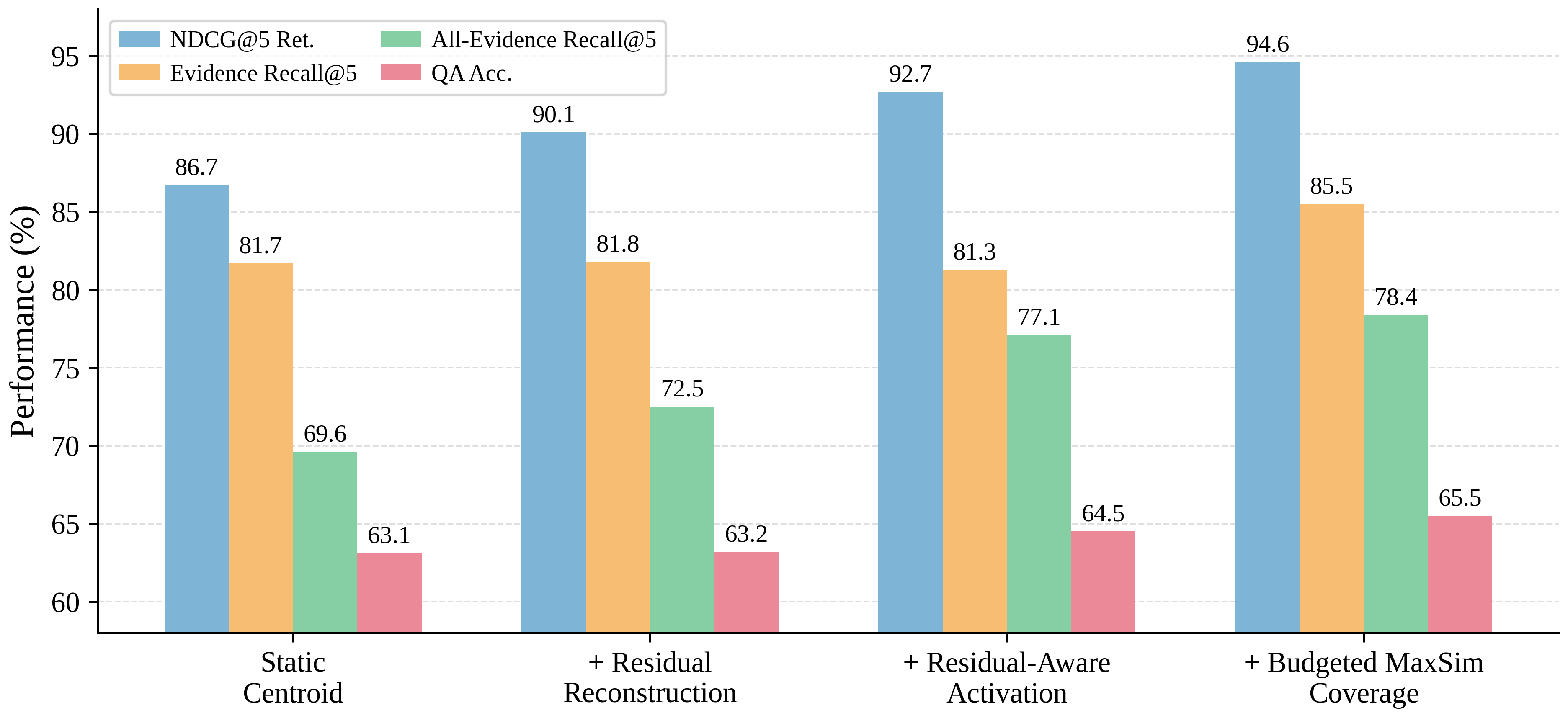}
    \caption{
    Progressive ablation of QCR using the same base grouping configuration.
    NDCG@5 retention is evaluated on ViDoRe v1 with ColQwen3, while evidence retrieval and QA follow the downstream evaluation protocol used in the main experiments.
    }
    \label{fig:ablation}
\end{figure}
Figure~\ref{fig:ablation} shows that the three components provide complementary benefits across retrieval and downstream QA metrics. Adding residual reconstruction increases NDCG@5 retention from 86.7\% to 90.1\%, demonstrating the benefit of preserving reconstructable within-group variation beyond static centroids alone.
Residual-aware activation further improves NDCG@5 retention from 90.1\% to 92.7\% and All-Evidence Recall@5 from 72.5\% to 77.1\%, despite a slight decrease in Evidence Recall@5 from 81.8\% to 81.3\%. This suggests that residual-aware group selection helps recover more complete sets of supporting evidence, contributing to an increase in QA accuracy from 63.2\% to 64.5\%.
Finally, budgeted MaxSim coverage achieves the best performance across all four metrics, increasing NDCG@5 retention to 94.6\%, Evidence Recall@5 to 85.5\%, All-Evidence Recall@5 to 78.4\%, and QA accuracy to 65.5\%. These results highlight the importance of selecting complementary query-specific vectors under a fixed budget for preserving relevant evidence and supporting downstream reasoning.

\subsection{Qualitative Analysis}
\label{app:qualitative}

We provide two additional qualitative examples that complement the case study presented in the main paper. While the main-text example focuses on preserving multiple query-relevant regions under aggressive compression, the following cases involve more fine-grained evidence localization in visually dense document layouts.

\begin{figure}[!t]
    \centering
    \includegraphics[width=\linewidth]{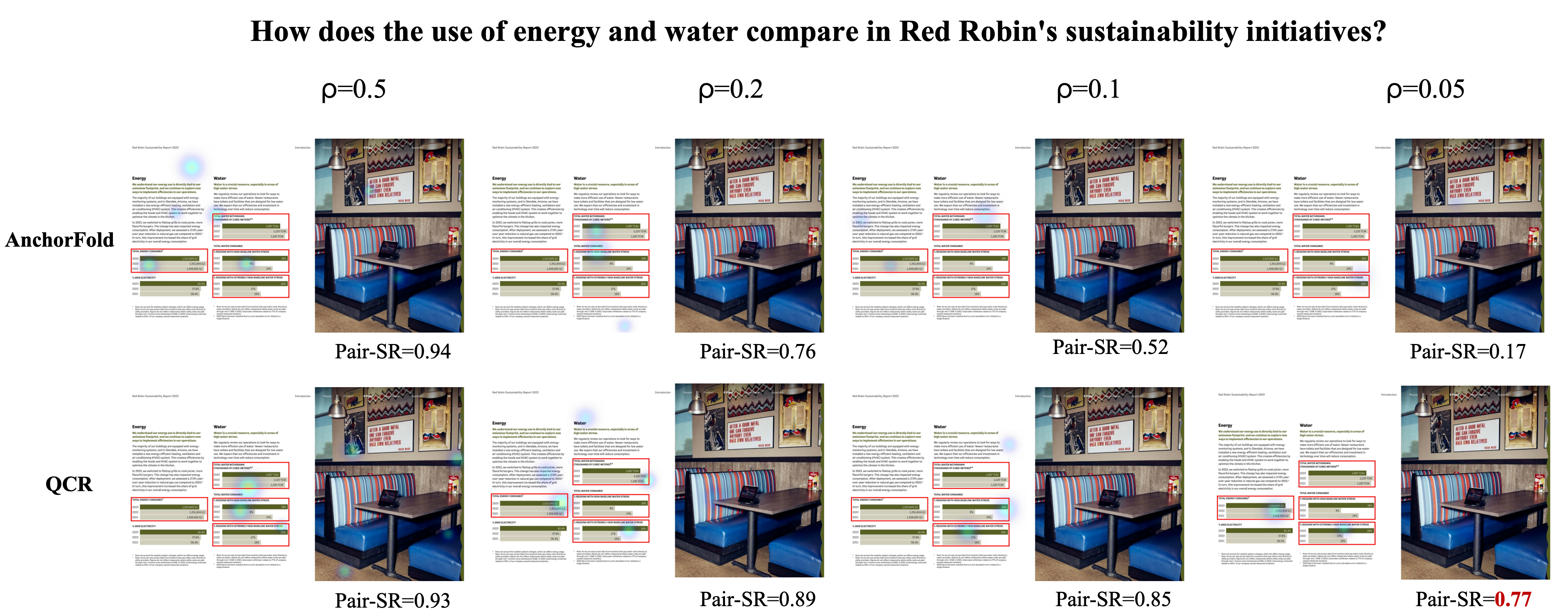}
    \caption{
    Qualitative comparison between AnchorFold and QCR for the query
    ``How does the use of energy and water compare in Red Robin's sustainability initiatives? ''
    under different storage ratios.
    The relevant evidence is embedded in a visually dense infographic containing dense \textbf{tabular layout} and textual elements.}
    \label{fig:qualitative_sample2}
\end{figure}

\begin{figure}[!t]
    \centering
    \includegraphics[width=\linewidth]{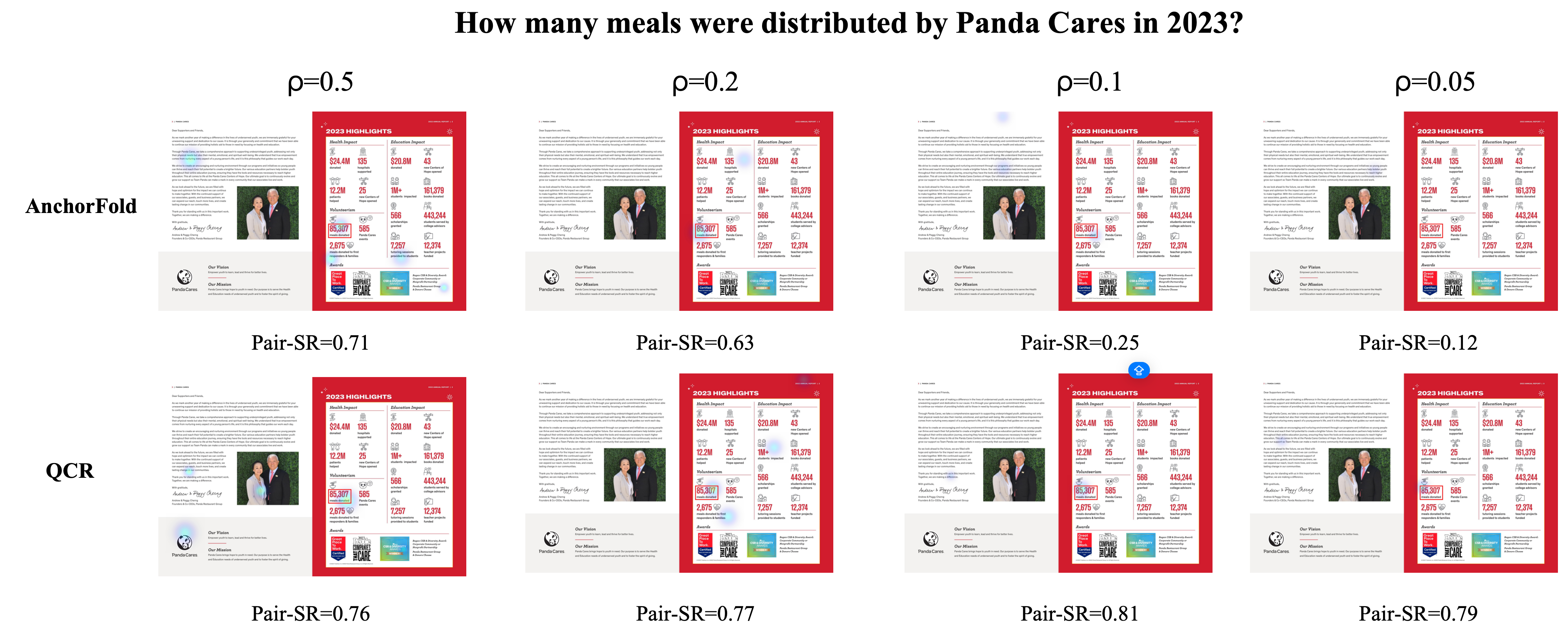}
    \caption{
    Qualitative comparison between AnchorFold and QCR for the query
    ``How many meals were distributed by Panda Cares in 2023?''
    under different storage ratios.
    The relevant evidence is embedded in a visually dense infographic containing many competing \textbf{image} and textual elements.}
    \label{fig:qualitative_sample3}
\end{figure}

The qualitative example in the main paper shows that QCR better preserves complementary matching signals when a query requires information from multiple semantic regions of the same page. Figures~\ref{fig:qualitative_sample2} and~\ref{fig:qualitative_sample3} extend this analysis to two more challenging cases, where the relevant evidence is highly localized and surrounded by visually competing content.
As shown in Fig.~\ref{fig:qualitative_sample2}, answering the query requires locating multiple precise numerical changes from a visually dense document and combining evidence from several local regions. Unlike coarse semantic matching, such queries depend on preserving multiple fine-grained regions simultaneously. When a page is represented by only a small number of fixed vectors, some of these localized signals can be attenuated during compression. As the storage ratio decreases, AnchorFold exhibits noticeably weaker responses over the distributed numerical evidence, whereas QCR continues to preserve strong matching signals across multiple relevant regions. 
As shown in Fig.~\ref{fig:qualitative_sample3}, the second case presents an even more visually complex setting. The target value is embedded in a dense infographic containing many nearby statistics with similar visual structures, requiring the retriever not only to localize the relevant region but also to distinguish it from several visually and semantically competing numerical cues. Under such conditions, static compression is more likely to merge fine-grained distinctions into a limited set of fixed representatives, weakening the signal associated with the realized query. In contrast, QCR maintains more stable query-relevant responses across different storage ratios, indicating that its benefit extends beyond preserving localized evidence to emphasizing the semantic directions most relevant to the current query among visually similar alternatives.

\end{document}

%% file: math_commands.tex
\usepackage{amsmath,amsfonts,bm}

\def\eqref#1{equation~\ref{#1}}

\def\1{\bm{1}}

\DeclareMathAlphabet{\mathsfit}{\encodingdefault}{\sfdefault}{m}{sl}
\SetMathAlphabet{\mathsfit}{bold}{\encodingdefault}{\sfdefault}{bx}{n}

